\documentclass{aa}  

\usepackage{graphicx}
\usepackage{xcolor}
\usepackage{txfonts}
\usepackage{lipsum}
\usepackage{lscape}             
\usepackage{placeins}           
                                
\usepackage{hyperref}
\hypersetup{
    colorlinks=true,
    linkcolor=cyan,
    citecolor=cyan,
    urlcolor=cyan,
    }

\begin{document}

   \title{\textit{Gaia} Data Release 4}

   \subtitle{Processing and validation of symbiotic star candidates}

   \titlerunning{\textit{Gaia} DR4: Symbiotic star candidates}

%
%
%

   \author{Jaroslav Merc\inst{1,2}\corrauth{jaroslav.merc@mff.cuni.cz}        
        \and Lorenzo Rimoldini\inst{3}
        \and Nicholas Chornay\inst{3}
        \and Panagiotis Gavras\inst{4} 
        \and Krzysztof Nienartowicz\inst{5}
        \and Gr\'{e}gory~Jevardat~de~Fombelle\inst{3}
        \and Berry Holl\inst{3,6}
        \and Marc Audard\inst{3,6}
        \and Claude Chaudet\inst{3}
        \and Nami Mowlawi\inst{3,6}
        \and Pedro García-Lario \inst{7}
        \and Dafydd Wyn Evans\inst{8}
        \and Marco Riello \inst{8}
        \and Laurent Eyer\inst{6}
        }

   \institute{Astronomical Institute of Charles University, V Hole\v{s}ovi\v{c}k{\'a}ch 2, Prague, 18000, Czech Republic
   \and
    Instituto de Astrof\'isica de Canarias, Calle Vía Láctea, s/n, E-38205 La Laguna, Tenerife, Spain
   \and
   Department of Astronomy, University of Geneva, Chemin d’Ecogia 16, 1290 Versoix, Switzerland
   \and Starion for European Space Agency, Camino bajo del Castillo, s/n, Urbanizacion Villafranca del Castillo, Villanueva de la Cañada, 28692, Madrid, Spain
   \and Sednai sàrl, 4 Rue de Marbiers, 1204, Geneva, Switzerland
    \and Department of Astronomy, University of Geneva, Chemin Pegasi 51, 1290 Versoix, Switzerland
    \and European Space Agency (ESA), European Space Astronomy Centre (ESAC), Camino Bajo del Castillo, s/n, Urbanizaci\'on Villafranca del Castillo, E-28692 Villanueva de la Ca\~nada, Madrid, Spain
    \and Institute of Astronomy, University of Cambridge, Madingley Road, Cambridge CB3 0HA, UK
}
   \date{Received September 17, 2026; Accepted October 23, 2026}

 
  \abstract
   {Symbiotic stars are among the rarer classes included in the \textit{Gaia} variability classification, making the construction of a reliable catalogue particularly challenging. The inclusion of synthetic H$\alpha$ photometry in \textit{Gaia} Data Release 4 (DR4) provides new opportunities for their identification, but also changes the nature of the dominant contaminants.}
   {We describe the preparation of the symbiotic-star class for the \textit{Gaia} DR4 variability pipeline, present the updated training sample, validate the resulting classifications, and assess the properties and reliability of the published catalogue.}
   {We constructed an updated training sample of 336 confirmed Galactic and extragalactic symbiotic stars and processed it through the \textit{Gaia} DR4 supervised variability classification. We validated the resulting candidates using infrared colour criteria, individual inspection of the \textit{Gaia} DR4 light curves and literature information, and comparison with the New Online Database of Symbiotic Variables (NODSV). We further investigated the distribution of the candidates in several observational parameter spaces to characterise the dominant sources of contamination.}
   {A total of 468 sources were published with \texttt{SYST} as the best class. Cross-matching with the NODSV shows that the sample comprises confirmed symbiotic stars from the training set, additional known symbiotics and candidates, and 75 objects that have not previously been suggested as symbiotic stars. In contrast to \textit{Gaia} DR3, where the dominant contaminants were pulsating red giants, the addition of synthetic H$\alpha$ photometry largely removes these sources, leaving contamination dominated by other emission-line objects, particularly Be stars, planetary nebulae, and post-asymptotic giant branch stars.}
   {The validation demonstrates that the \textit{Gaia} DR4 symbiotic-star catalogue provides a substantially cleaner sample than its \textit{Gaia} DR3 predecessor while identifying numerous promising new candidates for spectroscopic confirmation.}


   \maketitle
 \nolinenumbers 

\section{Introduction}

Symbiotic stars are long-period interacting binary systems composed of an evolved cool giant transferring material to a hot compact companion, most commonly a white dwarf. Their composite spectra, which combine absorption features of the cool giant with strong nebular emission lines and signatures of a hot ionising source, reflect a rich variety of physical processes occurring in these systems. Symbiotic stars serve as important laboratories for studying wind mass transfer, accretion, thermonuclear burning and outbursts, jet production, and binary evolution (see reviews by \citealt{2012BaltA..21....5M}; \citealt{2019arXiv190901389M}; \citealt{2025Galax..13...49M}). Because symbiotic systems typically contain accreting white dwarfs, they have been proposed as potential progenitors of Type Ia supernovae \citep{1992ApJ...397L..87M, 1999ApJ...522..487H,2013IAUS..281..162M, 2019MNRAS.485.5468I}.

Despite their astrophysical importance, the Galactic population of symbiotic stars remains poorly known. While population synthesis models predict the existence of thousands to hundreds of thousands of such systems in the Milky Way \citep[e.g.][]{2003ASPC..303..539M,2006MNRAS.372.1389L, 2025A&A...698A.155L}, only a few hundred have been confirmed observationally \citep[][]{2019RNAAS...3...28M,2019AN....340..598M,2026ApJS..285...45M,2019ApJS..240...21A}. This discrepancy, central to ongoing efforts to identify the missing symbiotic population, arises at least in part from strong observational biases and the heterogeneous nature of historical discoveries, which were often serendipitous or occurred as by-products of surveys targeting other classes of objects. In recent years, the advent of large-scale photometric and spectroscopic surveys has substantially advanced the search for new symbiotic stars, although many efforts remain limited to specific regions of the sky, such as the Galactic plane. Contemporary searches typically combine multiwavelength photometry, variability characterisation, and machine-learning techniques to identify candidates \citep[see e.g.][]{2021MNRAS.502.2513A,2023MNRAS.519.6044A,2024ApJ...962..126X,2025MNRAS.543.2292L,2025ApJ...987..147C,2025ApJ...995...14Z,2026MNRAS.545f2146M}, which are then followed spectroscopically to confirm their nature.

The \textit{Gaia} mission has provided an unprecedented, homogeneous view of the Milky Way, providing high-precision astrometry, broad-band photometry, low-resolution spectroscopy, and variability information for about two billion sources \citep[][]{2016A&A...595A...1G}. The \textit{Gaia} Data Release 3 (DR3) variability classification pipeline included symbiotic stars as a dedicated class for the first time \citep[][]{2023A&A...674A...1G, 2023A&A...674A..13E,2023A&A...674A..14R}. The \textit{Gaia} DR3 catalogue therefore represents the first all-sky, systematically selected sample of candidate symbiotic stars produced within the \textit{Gaia} processing framework. However, subsequent investigations reveal significant contamination in the DR3 symbiotic-star classifications by other classes of objects, mainly pulsating giants \citep[][]{2026MNRAS.546ag105A,2026MNRAS.551g1344M}. These limitations primarily reflect a combination of factors, including the incompleteness and bias of the training set available at the time, the intrinsic heterogeneity of symbiotic systems, and the difficulty of separating them from contaminants using the DR3 feature space. In particular, the variability of symbiotic binaries, often driven either by orbital modulation or by the pulsations of the red giant component, can closely resemble that of single pulsating giants in terms of both light-curve morphology and characteristic timescales, while their locations in colour–magnitude space also largely overlap (see also Sect.~4.2 and Fig.~4 of \citealt{2026MNRAS.546ag125M} and discussion in Sect. 3.1 of \citealt{2026MNRAS.551g1344M}).

The treatment of symbiotic stars within the \textit{Gaia} variability classification has been substantially revised in preparation for Data Release 4 (DR4; \citep[][]{DR4-DPACP-297}) . This paper describes the construction of the updated training sample (Sect. \ref{sec:training}) and its implementation within the \textit{Gaia} DR4 supervised classification pipeline \citep[][]{DR4-DPACP-255,DR4-DPACP-258}. In Sect. \ref{sec:classification}, we present the adopted validation strategy used to define the published \texttt{SYST}\footnote{\texttt{SYST} is the label assigned to symbiotic stars in \textit{Gaia} DR4 tables.} best class, including infrared-based filtering and manual inspection. In Sect. \ref{sec:nodsv} we present the comparison with the New Online Database of Symbiotic Variables (NODSV). We analyse the properties of the resulting sample, characterise the dominant sources of contamination, and highlight the impact of the newly introduced synthetic H$\alpha$ photometry on the classification performance compared to \textit{Gaia} DR3. We also present the sample of new symbiotic-star candidates identified by the \textit{Gaia} DR4 classifier, providing a well-characterised starting point for future spectroscopic confirmation and studies of interacting binaries in the \textit{Gaia} era. Finally, Sect. \ref{sec:light_curves} demonstrate the potential of \textit{Gaia} DR4 epoch photometry beyond the search for new symbiotic stars.

\section{Training set of symbiotic stars for \textit{Gaia} DR4}\label{sec:training}
For the \textit{Gaia} DR3 variability classifier, the sample of symbiotic stars was initially assembled by automated cross-matching of the literature compilations of known systems, primarily those of \citet{2000A&AS..146..407B} and \citet{2019ApJS..240...21A}, with \textit{Gaia} sources \citep{2023A&A...674A..22G}. This cross-match was followed by a selection of sources for the variability-classification training sample. A subsequent reassessment of the symbiotic sample by \citet{2026MNRAS.551g1344M} revealed several shortcomings. The original cross-match contained some incorrect source identifications and duplicate entries, partly resulting from the statistical nature of the cross-matching and from inaccuracies in the literature coordinates and, in some cases, magnitudes. In addition, the training sample comprised a heterogeneous mixture of confirmed symbiotic stars and literature candidates, some of which have since been reclassified as non-symbiotic objects. 

Due to the relatively small number of known symbiotic stars, the quality of the training sample is particularly important to achieve a high-purity classifier. For the \textit{Gaia} DR4 variability pipeline, we therefore manually curated the training sample of symbiotic systems. Unlike in DR3, we included only (mostly spectroscopically) confirmed symbiotic stars and excluded all unconfirmed literature candidates. This decision was motivated by the highly heterogeneous nature of candidate classifications in the literature, ranging from objects with spectra strongly indicative of symbiotic activity to much less secure candidates selected solely on the basis of photometric colours or other indirect criteria. We primarily compiled the sample from the NODSV \citealt{2019RNAAS...3...28M,2019AN....340..598M,2026ApJS..285...45M}, complemented by newly confirmed systems identified through ongoing spectroscopic follow-up programmes. Some of these discoveries have since been published and incorporated into the NODSV during the preparation of this paper \citep[e.g.][]{2026MNRAS.545f2146M,2026MNRAS.551g1344M}.

In addition to restricting the sample to confirmed systems, we manually verified the association between every symbiotic star and its corresponding \textit{Gaia} source before training. We paid particular attention to the infrared properties of each object (from external catalogues), because the red giant component, which dominates the infrared emission, provides a robust consistency check of the source identification. This procedure minimises the risk of associating a symbiotic star with an unrelated nearby \textit{Gaia} source, one of the issues identified in the DR3 cross-match table of \citet[][]{2023A&A...674A..22G}, which affects approximately 9\% of the DR3 sample \citep[][]{2026MNRAS.551g1344M}.

The initial input catalogue comprised 400 confirmed symbiotic stars. However, not all known systems have a suitable \textit{Gaia} counterpart, particularly the faintest Galactic objects and many extragalactic symbiotic stars. Furthermore, the variability pipeline required each source to have at least five G-band measurements after operator filtering \citep{DR4-DPACP-255} and at least one Blue Photometer (BP) and Red Photometer (RP) measurement. These requirements reduced the sample to 360 objects. We then performed an additional manual quality assessment and excluded sources with unreliable or poorly sampled \textit{Gaia} DR4 photometry. These were primarily very faint extragalactic systems in M31, M33, NGC~205, and NGC~6822, as well as a few heavily dust-obscured Galactic symbiotic stars with insufficient signal in the \textit{Gaia} passbands. Because variability is one of the key discriminating features of the classifier, we also excluded a small number of sources with short, nearly featureless time series (characterised by Abbe values $\sim1$) and some objects that exhibited only monotonic long-term fading during the \textit{Gaia} observing interval.

After applying all selection and quality-control procedures, the final training sample consisted of 336 confirmed symbiotic stars. This curated sample formed the basis for the variability classification presented in the remainder of this paper.

\begin{figure}
\centering
\includegraphics[width=\columnwidth]{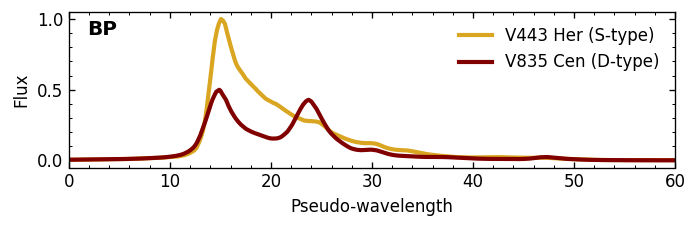}
\includegraphics[width=\columnwidth]{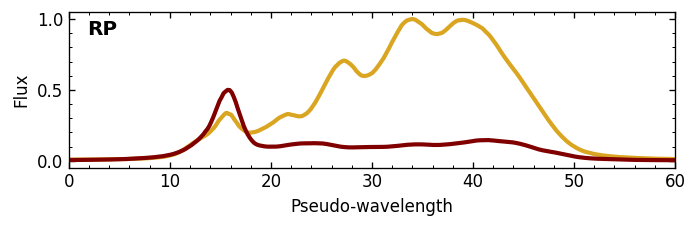}
\caption{\textit{Gaia} DR4 internal XP spectra of the S-type symbiotic star V443~Her and the D-type symbiotic star V835 Cen. The spectra are shown on the internal pseudo-wavelength scale, with wavelength increasing from right to left for BP and from left to right for RP.}
\label{fig:xp}
\end{figure}

The training sample included both S-type (`stellar') and D-type (`dusty')  symbiotic stars. This classification is typically inferred from infrared observations: S-types are dominated by the normal stellar photosphere of the red giant, whereas D-types show a substantial contribution from circumstellar dust. The distinction is also relevant at optical wavelengths: S-types typically exhibit a prominent red-giant continuum with molecular absorption bands, such as those produced by TiO, whereas the optical spectra of D-types can be dominated by nebular emission and may consequently resemble those of planetary nebulae, with little or no clearly detectable red-giant continuum (see examples of both types in Fig. \ref{fig:xp}).

We did not restrict the training set to shell-burning symbiotic stars that exhibit the strong optical emission lines that are also readily detectable in \textit{Gaia} XP spectra (Fig. \ref{fig:xp}). Instead, we intended to represent the full diversity of the known symbiotic star population, including accretion-powered systems with weak emission-line spectra. Such systems may lack sufficiently strong emission lines to be identified spectroscopically from \textit{Gaia} XP data alone and are often recognised instead through signatures such as ultraviolet excess, rapid flickering, or X-ray emission. However, none of these diagnostics is available to the \textit{Gaia} variability classifier, a point that becomes relevant when discussing the classification features and performance in the following sections.

\section{Supervised classification of variable sources and the \textit{Gaia} DR4 symbiotic-star sample}\label{sec:classification}

Symbiotic stars were classified as part of the supervised variability classification pipeline based on the XGBoost algorithm \citep[][]{DR4-DPACP-255,DR4-DPACP-258}. Sources first had to be identified as variable by the general variability detection module \citep{DR4-DPACP-244} before entering the supervised classification stage. The classifier subsequently assigned scores for 48 variability classes and subclasses. We note that, in contrast to some variability classes that were subject to dedicated `specific object studies', symbiotic stars were not processed by a class-specific pipeline but were treated in the same manner as the other classes within the supervised variability classification.

The classifier employed a feature set combining variability statistics, photometric colours, and source astrometry \citep[see more details in][]{DR4-DPACP-258}. Compared to \textit{Gaia} DR3, one of the most important improvements for the classification of symbiotic stars is the inclusion of synthetic photometry derived from the XP spectra in several external photometric systems. These comprise Sloan Digital Sky Survey (SDSS; $ugriz$; four independent colours), Johnson--Kron--Cousins ($UBVRI$; four colours), and the INT Photometric H-Alpha Survey (IPHAS; $r$, H$\alpha$, $i$; two colours). In particular, the synthetic IPHAS H$\alpha$ photometry provides a powerful diagnostic of strong H$\alpha$ emission, one of the defining observational characteristics of the majority of symbiotic stars. Narrow-band H$\alpha$ photometry has long been one of the primary tools for identifying symbiotic star candidates in photometric surveys \citep[see e.g.][]{2008A&A...480..409C,2010A&A...509A..41C,2013MNRAS.432.3186M,2014MNRAS.440.1410M,2014A&A...567A..49R,2026MNRAS.545f2146M}, and its inclusion therefore represents a significant enhancement over the DR3 feature set.

For many variability classes, including symbiotic stars, a dedicated binary one-versus-rest (Ovr) classifier was trained to distinguish members of that class from all other variable sources. The \texttt{Ovr} classifier score corresponds to the output of these binary classifiers, while the \texttt{OvrCv} score provides the corresponding cross-validation prediction for the training sources.

The classifier assigned a class to every source, with a corresponding score reflecting the confidence of the classification; subsequent validation procedures were used to identify a subset of reliable sources for each class. For symbiotic stars, we performed this validation manually, as described below. However, although only validated sources were published with \texttt{best\_class = } \texttt{'SYST'}, the complete classification output is available in the \textit{Gaia} DR4 archive. Consequently, users can retrieve the symbiotic-star classifier score for any source \citep[see more in][]{DR4-DPACP-258}.

\subsection{Selection of the \texttt{SYST} best class}\label{sec:best}

Symbiotic stars are among the rarer classes included in the \textit{Gaia} variability classification, with only a few hundred confirmed Galactic systems currently known. Consequently, every new reliable candidate is potentially important for improving our understanding of the Galactic symbiotic star population. For this reason, we did not base the selection of \texttt{SYST} best class solely on the classifier output, but additionally validated it manually. The validation aimed both to maximise the purity of the published sample and to protect this small variability class against confusion with much more numerous classes exhibiting partially similar photometric behaviour, most notably long-period variables (LPVs).

As a starting point, we investigated the classifier score threshold to be adopted for the Ovr classifier. We selected sources with an \texttt{Ovr} probability of at least 0.5, corresponding to the natural decision threshold of the binary classifier. This yielded an initial sample of 584 sources. Lowering the threshold to 0.1 increased the sample size only to approximately 1300 sources, while introducing substantially higher contamination without a comparable gain in the number of strong new candidates. We therefore adopted an \texttt{Ovr} probability threshold of $\geq 0.5$ for the subsequent validation. We added an additional 11 training-set objects that were trained in other classes but classified as symbiotic stars, with cross-validation probabilities exceeding 0.5 but lower \texttt{Ovr} probability values, bringing the total to 595 objects. The list of these 595 objects can be retrieved from \textit{Gaia} DR4 tables using the query below:
\begin{verbatim}
SELECT DISTINCT(source_id)
FROM gaiadr4.vari_classifier_result
WHERE prob_syst > 0.5
\end{verbatim} 

\begin{figure}
\centering
\includegraphics[width=\columnwidth]{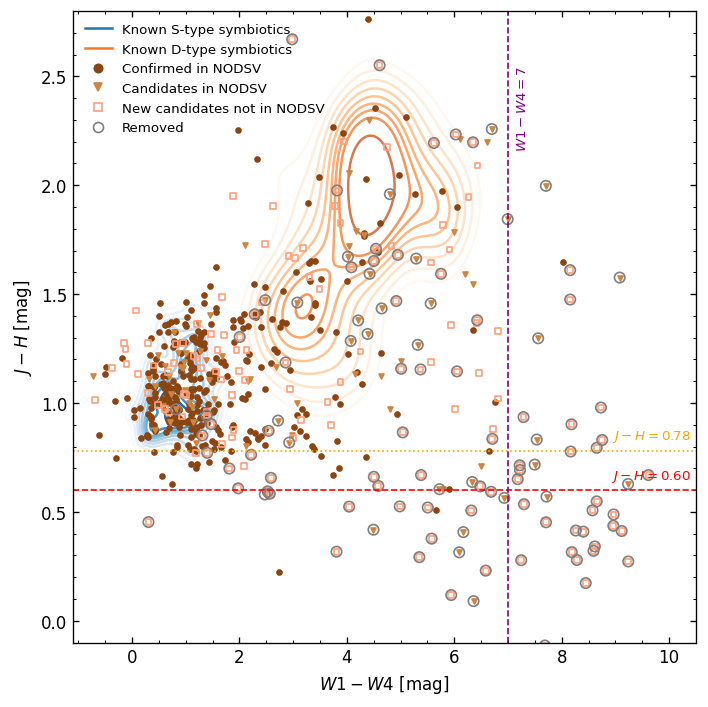}
\caption{Near- and mid-infrared colour distribution of the \texttt{SYST} candidates. The background contours show the distributions of confirmed Galactic S-type (blue) and D-type (orange) symbiotic stars from the training sample. Symbols distinguish sources among the 595 objects in the initial classifier output (see Sect. \ref{sec:best}): previously confirmed symbiotic stars (brown circles), objects already listed as symbiotic candidates in the NODSV (brown triangles), and new candidates not present in the  NODSV (open squares). Objects rejected during the validation procedure,  including those rejected by criteria other than IR cuts, are highlighted by grey circles. The horizontal lines indicate the adopted $J-H=0.60$ mag and $J-H=0.78$ mag selection criteria, while the vertical line marks the $W1-W4=7$ mag cut.}
\label{fig:ir_cuts}
\end{figure}

\begin{figure*}
\centering
\includegraphics[width=0.48\linewidth]{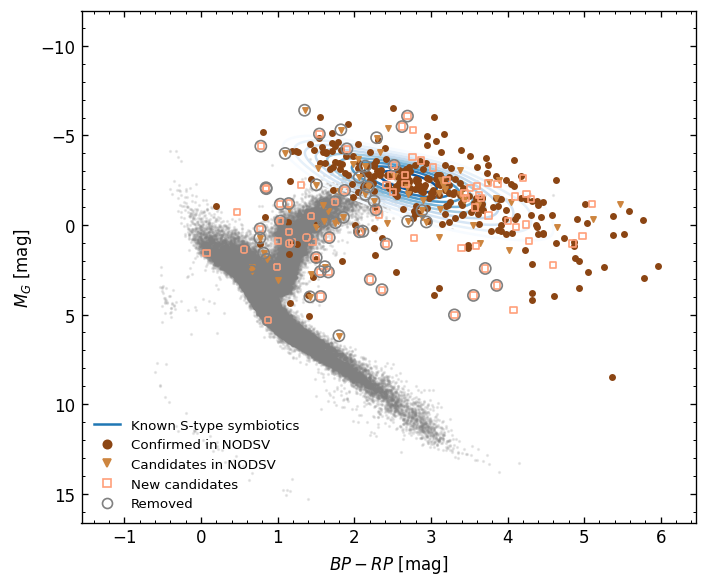}
\includegraphics[width=0.48\linewidth]{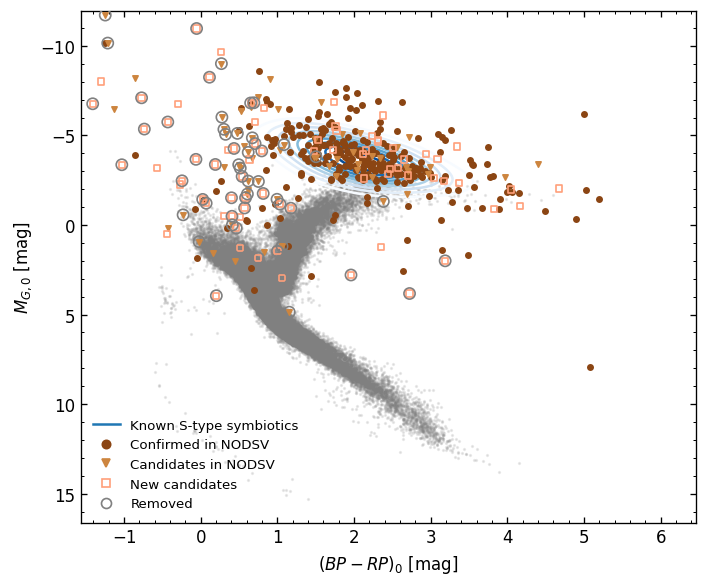}
\caption{Observed (left) and extinction-corrected (right) \textit{Gaia} colour--absolute-magnitude diagrams of the 595 objects in the initial symbiotic sample analysed in this work. Absolute magnitudes were estimated using distances obtained from the simple inversion of the \textit{Gaia} DR4 parallaxes. The right panel additionally applies extinction corrections derived with the {\tt mwdust} package and combined 3D dust maps, whereas the left panel shows the observed quantities. Blue contours indicate the distribution of confirmed symbiotic stars from the NODSV. The symbols are the same as in Fig. \ref{fig:ir_cuts}. Although the simple distance estimates and extinction corrections lead to noticeable overcorrections for some individual sources, the comparison demonstrates that a substantial fraction of the rejected contaminants are intrinsically hot stars reddened by interstellar extinction. After dereddening, these sources move away from the locus occupied by symbiotic stars.}
\label{fig:hr_position}
\end{figure*}

\begin{figure}
\centering
\includegraphics[width=0.95\columnwidth]{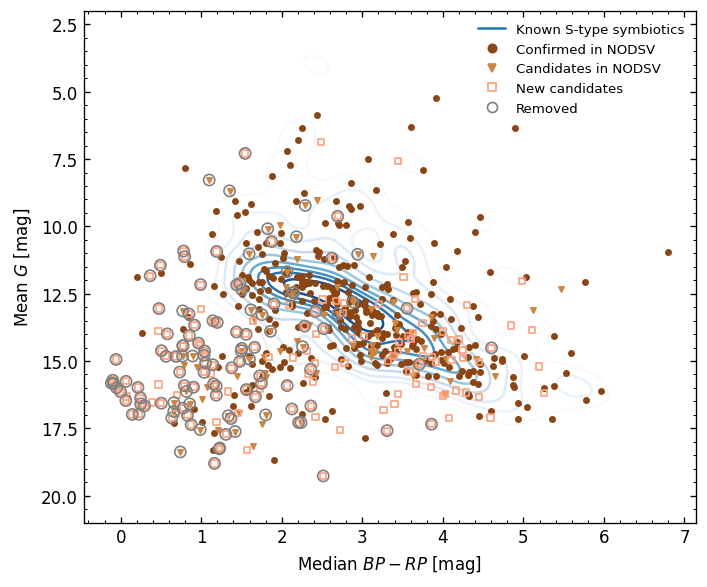}
\includegraphics[width=0.95\columnwidth]{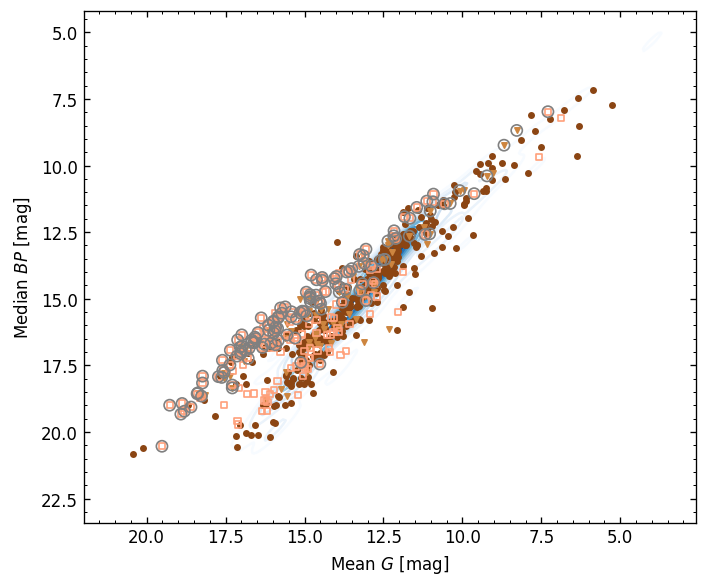}
\includegraphics[width=0.95\columnwidth]{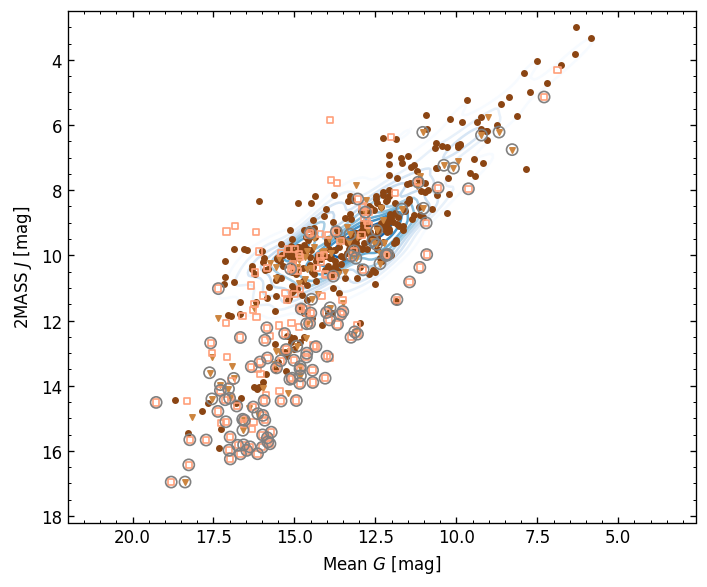}
\caption{Observed photometric properties of the sample. Top: Observed \textit{Gaia} colour--magnitude diagram using the apparent $G$ magnitude and observed $BP-RP$ colour. Middle and bottom: Observed $G$ magnitude as a function of the observed $BP$ and 2MASS $J$ magnitudes, respectively. Blue contours indicate the distribution of confirmed S-type symbiotic stars from the NODSV. In contrast to Fig.~\ref{fig:hr_position}, these diagrams are based entirely on observed quantities and therefore do not depend on astrometric distances or extinction corrections. The symbols are the same as in Fig. \ref{fig:ir_cuts}.}
\label{fig:diagnostic}
\end{figure}

Before manual inspection, we applied a set of simple infrared-based filters based on the Two Micron All Sky Survey (2MASS; \citealt{2006AJ....131.1163S}) and the Wide-field Infrared Survey Explorer (WISE; \citealt{2010AJ....140.1868W}) to remove the most obvious contaminants \citep[see e.g.][]{2014A&A...567A..49R,2019MNRAS.483.5077A,2021MNRAS.502.2513A}. These cuts exploit the fact that symbiotic stars contain a red giant donor, which dominates the near-infrared emission. We maximised completeness by adopting slightly more permissive criteria than are typically used in searches for symbiotic star candidates. In particular, for sources with intermediate near-infrared colours, we applied the cuts only to objects with relatively low classifier confidence (\texttt{Ovr} probability $< 0.8$), thereby retaining borderline infrared cases when they were classified as symbiotic stars with high confidence. We rejected sources satisfying any of the following criteria (see Fig.~\ref{fig:ir_cuts}):

\begin{itemize}
    \item no 2MASS counterpart and \texttt{Ovr} probability$ < 0.8$;
    \item $J-H < 0.60$ mag;
    \item $J-H < 0.78$ mag and \texttt{Ovr} probability$ < 0.8$;
    \item $W1-W4 > 7$ mag.
\end{itemize}

These criteria removed 76 sources from the initial sample. Although three previously confirmed symbiotic stars formally satisfied the rejection criteria, they were retained in the published catalogue following individual inspection. Given the very small size of the symbiotic-star class, per-source validation was considered preferable to maximise completeness without significantly compromising purity.

We then individually inspected the remaining candidates, including their \textit{Gaia} DR4 light curves and available information from the literature. We rejected an additional 51 sources; these were predominantly previously known non-symbiotic objects, including confirmed mimics, as well as several Be stars and young stellar object (YSOs). The nature of these contaminants is well illustrated by the comparison of the observed and extinction-corrected \textit{Gaia} colour--absolute-magnitude diagrams shown in Fig.~\ref{fig:hr_position}. We computed the extinction correction using the {\tt mwdust} package \citep{2016ApJ...818..130B}, based on the combined 3D dust maps of \citet{2003A&A...409..205D}, \citet{2006A&A...453..635M}, and \citet{2019ApJ...887...93G}. We estimated distances from the simple inversion of the \textit{Gaia} parallaxes\footnote{Only objects with positive parallaxes with S/N $\geq$ 3 are shown in the figure.} and used them only for illustrative purposes. Consequently, the extinction corrections are not expected to be accurate for every individual object and may over- or underestimate the true reddening in some cases. Furthermore, as discussed by \citet{2026MNRAS.546ag125M}, D-type symbiotic stars may occupy a broad range of positions in the colour--absolute-magnitude diagram because they experience additional circumstellar extinction from dust produced by their Mira donors, which is not accounted for by corrections based solely on the interstellar extinction. For these reasons, we did not apply cuts based on the colour--absolute-magnitude diagram during the validation process. Nevertheless, the comparison clearly demonstrates that many of the rejected contaminants are intrinsically blue emission-line objects that were shifted into the region occupied by symbiotic stars by strong interstellar reddening. This explains why the classifier, which did not include extinction as an explicit input feature, assigned them relatively high probabilities.

Figure~\ref{fig:diagnostic} provides a complementary view of the observed photometric properties of the candidates without relying on astrometric distances or extinction corrections. The top panel shows the observed \textit{Gaia} colour--magnitude diagram using the apparent $G$ magnitude and the observed $BP-RP$ colour. The middle and bottom panels compare the observed $G$ magnitude with the observed $BP$ and 2MASS $J$ magnitudes, respectively. Although none of these diagrams were used directly as part of the validation procedure, they clearly demonstrate that the sources rejected during the manual inspection occupy a different region of the parameter space than the confirmed and retained symbiotic stars. The observed separation between the two populations provides an independent consistency check of the adopted validation strategy.

\begin{figure*}
\centering
\includegraphics[width=0.95\linewidth]{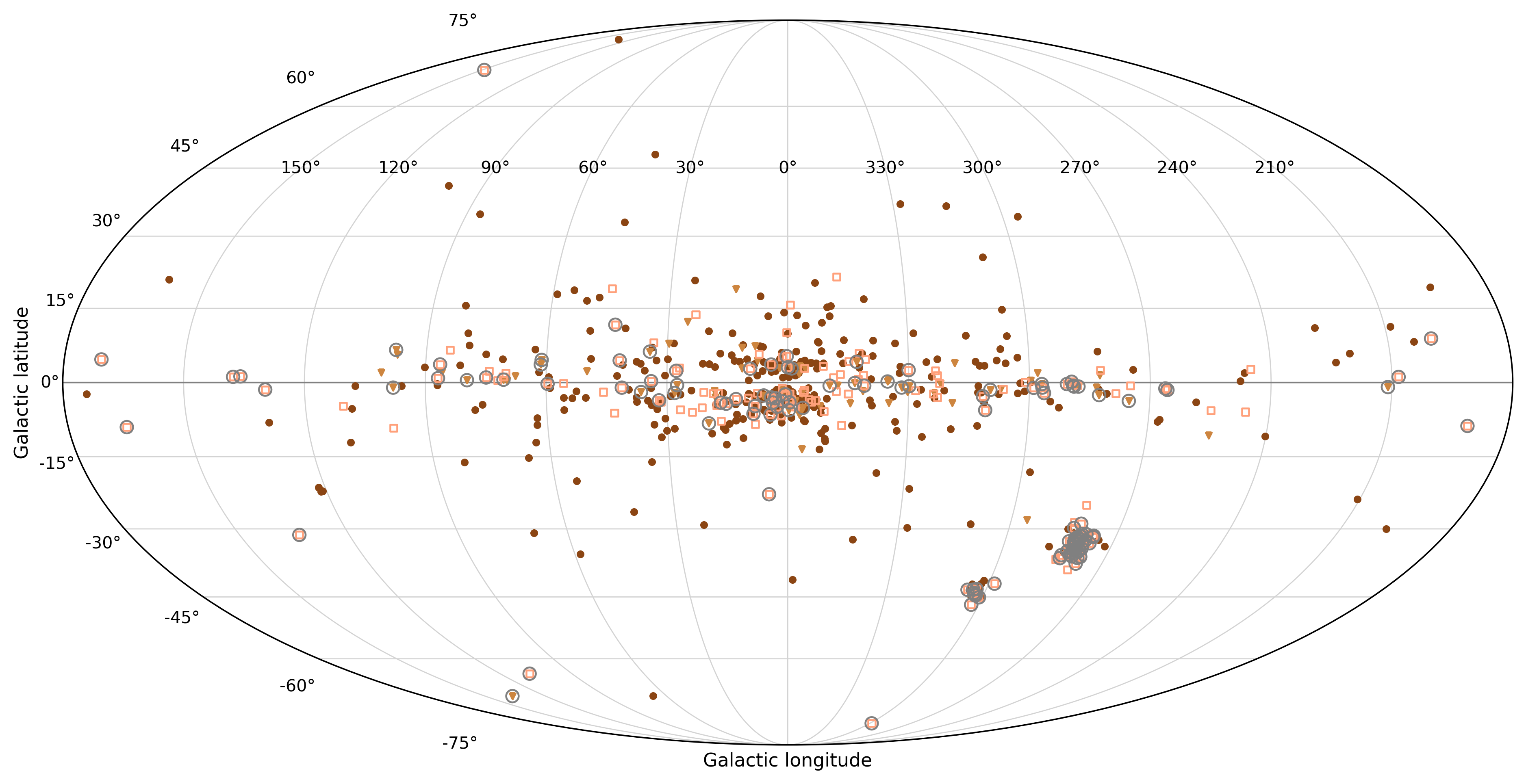}
\caption{Sky distribution of 595 objects in the initial classifier output, in Galactic coordinates. The symbols are the same as in Fig. \ref{fig:ir_cuts}.}
\label{fig:sky_distribution}
\end{figure*}

The sky distribution of the sample is shown in Fig.~\ref{fig:sky_distribution}. As expected, the sources are strongly concentrated toward the Galactic plane, reflecting both the intrinsic spatial distribution of Galactic symbiotic stars and the composition of the training set. A noticeable concentration is also present toward the Large and Small Magellanic Clouds, whose confirmed symbiotic stars were included in the training sample. However, owing to their greater distances and correspondingly fainter apparent magnitudes, classification in these regions is more strongly affected by contamination, and a larger fraction of the initially selected candidates was rejected during the validation procedure.

The infrared filtering and subsequent manual validation removed a total of 127 objects from the initial sample of 595 sources. The final \texttt{SYST} best-class sample therefore contains 468 unique sources\footnote{We note that Gaia DR4 source 5852529218799852288, corresponding to the known symbiotic star WRAY 15-1180, is inadvertently missing among the published symbiotic stars.}. Users interested in obtaining the source identifiers, probabilities, and coordinates of all objects assigned to the \texttt{SYST} best class should query the \texttt{Ovr} entries in the \texttt{vari\_classifier\_result} table, which provides a single entry for each source: 
\begin{verbatim}
SELECT 
    v.source_id, 
    v.classifier_best_class_name, 
    v.classifier_best_class_prob, 
    v.prob_syst, 
    g.ra, 
    g.dec
FROM gaiadr4.vari_classifier_result AS v
JOIN gaiadr4.gaia_source AS g 
    ON v.source_id = g.source_id
WHERE v.classifier_best_class_name = 'SYST'
    AND v.classifier_name = 'Ovr'
\end{verbatim}
Alternatively, for unique \texttt{sourceid} values only, a simpler query can be used: 
\begin{verbatim}
SELECT DISTINCT(source_id)
FROM gaiadr4.vari_classifier_result
WHERE classifier_best_class_name = ’SYST’
\end{verbatim}

For sources belonging to the training sample, an additional \texttt{OvrCv} entry reports the probabilities obtained during cross-validation (see below). As cross-validation is performed only for the training sample, these entries do not cover all sources assigned to the \texttt{SYST} best class. In Sect.~\ref{sec:nodsv}, we compare this validated sample with the NODSV to assess its composition and identify previously unknown symbiotic star candidates.

\subsection{Classifier probabilities}\label{sec:probs}

We used the published \texttt{Ovr} probability as the primary classifier score throughout the validation and selection of the published \texttt{SYST} sample. For sources that were part of the symbiotic-star training set, the corresponding cross-validation probability (\texttt{OvrCv}) provides an independent estimate of the classifier confidence, as it is obtained from models that were not trained on the source being evaluated.

\begin{figure}
\centering
\includegraphics[width=\linewidth]{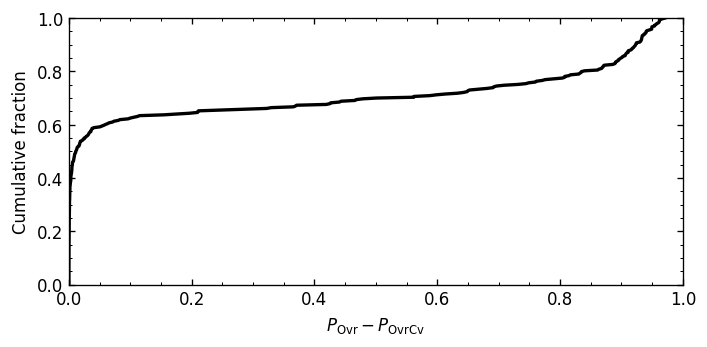}
\includegraphics[width=\linewidth]{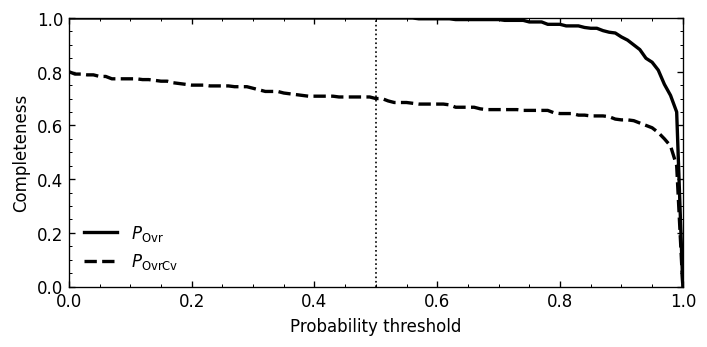}
\caption{Comparison of the classification probabilities assigned by the \texttt{Ovr} and \texttt{OvrCv} models for confirmed symbiotic stars from the training set. 
Top: Empirical cumulative distribution of the differences between the classification probabilities, defined as $P_{\mathrm{Ovr}}-P_{\mathrm{OvrCv}}$, where $P_{\mathrm{Ovr}}$ and $P_{\mathrm{OvrCv}}$ denote the probabilities assigned by the non-cross-validated and cross-validated models, respectively.
Bottom: Completeness of the \texttt{SYST} classification for the confirmed symbiotic stars as a function of the probability threshold. The solid and dashed lines show the results for the \texttt{Ovr} and \texttt{OvrCv} probabilities, respectively. The vertical dotted line marks the adopted probability threshold of $P=0.5$.}
\label{fig:prob_diff}
\end{figure}

Although we did not use the \texttt{OvrCv} probabilities as the primary selection criterion, we inspected them for the confirmed symbiotic stars included in the training sample. Approximately one-third of the training objects received cross-validation probabilities below the adopted threshold of 0.5 and would therefore have been formally rejected if the cross-validation score had been applied as a strict selection criterion (Fig.~\ref{fig:prob_diff}). Nevertheless, we explicitly retain these bona fide symbiotic stars in the published \texttt{SYST} sample. We note that in this case, shifting the threshold to 0.1 would increase completeness by approximately 8\% but double the contamination.

Most of the objects assigned lower \texttt{OvrCv} probabilities are either accreting-only symbiotic stars with relatively weak emission lines or D-type systems whose photometric variability is dominated by large-amplitude Mira pulsations. Both characteristics are also common among LPVs, one of the classes included in the classification pipeline (and in the \texttt{REST} class of the \texttt{SYST} \texttt{Ovr}), making these systems more difficult to distinguish from LPVs. This interpretation is supported by the predicted classes: among the confirmed symbiotic stars with \texttt{OvrCv} probabilities below the adopted threshold, 70\% would have been classified as LPVs, 16\% as Mira variables, and 4\% as members of the \texttt{L} class (slow or irregular variables). The remaining handful of objects comprises three active galactic nuclei (AGNs), two ellipsoidal variables, two YSOs, and one Cepheid, which is an extragalactic symbiotic star in the Large Magellanic Cloud.

As noted above, the complete set of classifier probabilities is available in the \textit{Gaia} archive, allowing users to construct their own samples by applying different probability thresholds or additional selection criteria. This also enables the inclusion of sources not assigned the published \texttt{SYST} best class or the application of more stringent cuts. The behaviour of the confirmed symbiotic stars in the cross-validation also suggests that some genuine symbiotic stars may remain hidden among sources assigned to the LPV, Mira, or \texttt{L} classes, particularly those whose variability is dominated by large-amplitude pulsations or whose emission-line signatures are relatively weak. Such objects may represent promising targets for future searches.

\section{Cross-match with the NODSV}\label{sec:nodsv}

To assess the current classification status of the sources, we cross-matched the initial sample of 595 objects with the NODSV (\citealt{2019RNAAS...3...28M,2019AN....340..598M,2026ApJS..285...45M}). A total of 437 objects were already present in the database.

As expected, we recovered the majority of previously confirmed symbiotic stars. This is not surprising, since a large fraction of them formed the curated training sample and therefore received high classification probabilities. Moreover, as discussed in Sect.~\ref{sec:probs}, previously confirmed symbiotic stars included in the training set were not rejected solely on the basis of their cross-validation probabilities. In total, the NODSV currently lists 340 objects as confirmed symbiotic stars, including four systems that were not part of the training sample. This number also includes the three confirmed systems that formally failed the infrared selection criteria, but were retained in the published \texttt{SYST} sample following individual inspection.

The NODSV lists another 87 objects as symbiotic star candidates, which were not known to the classifier because they were not included in the training set). We rejected 34 of these during the validation procedure and retained the remaining candidates in the published \texttt{SYST} sample. Nevertheless, as discussed in detail by \citet{2026MNRAS.551g1344M}, these systems should not currently be regarded as confirmed symbiotic stars, as they require spectroscopic confirmation.

Finally, ten objects are present in the NODSV catalogue of misclassified systems. These sources were previously proposed as symbiotic stars in the literature but were subsequently shown to belong to other classes and are therefore no longer considered symbiotic stars. We excluded these from the \texttt{SYST} best class.

\subsection{Previously unlisted sources}
The remaining 158 objects were not previously listed in the NODSV. Of these, we rejected 83 during the infrared filtering and subsequent manual validation described above. These rejected sources are dominated by known reddened Be stars, as discussed above, although the sample also contains several spectroscopically confirmed planetary nebulae and post-asymptotic giant branch (post-AGB) stars, together with a small number of other contaminants. Although these 83 objects are unlikely to represent genuine symbiotic stars, they may nevertheless be of interest to the community. Their selection by the classifier indicates that they share some of the variability or photometric characteristics of symbiotic stars, potentially pointing to unusual properties worthy of further investigation. For example, some planetary nebulae may host binary central stars whose variability resembles that of symbiotic systems.

The nature of the contaminants differs markedly from that found in the \textit{Gaia} DR3 symbiotic-star catalogue. In DR3, contamination was dominated by pulsating red giants \citep[][]{2026MNRAS.551g1344M}, whereas such objects are almost absent from the DR4 candidate sample. Instead, the remaining contaminants are predominantly emission-line objects. This improvement results from the inclusion of synthetic H$\alpha$ photometry among the classification features, which substantially enhances the ability of the classifier to distinguish ordinary red giants from emission-line systems. However, it also naturally increases the similarity between symbiotic stars and other classes of photometrically red emission-line objects.

\subsection{New symbiotic candidates from \textit{Gaia} DR4}

A total of 75 sources assigned the \texttt{SYST} best class have not previously been reported as symbiotic stars in the literature (Table \ref{tab:coordinates}). These objects therefore represent new symbiotic star candidates identified through the supervised variability classification in \textit{Gaia} DR4.

A preliminary cross-match with the  Set of Identifications, Measurements and Bibliography for Astronomical Data (SIMBAD) database \citep[][]{2000A&AS..143....9W} shows that all but 14 candidates are already present in the literature. Among these, 52 are associated with object types broadly consistent with symbiotic stars, including long-period variables, Mira variables, and AGB stars, three of which three are classified as carbon stars or carbon star candidates. A further five objects are already recognised as emission-line sources.

\begin{figure}
\centering
\includegraphics[width=\linewidth]{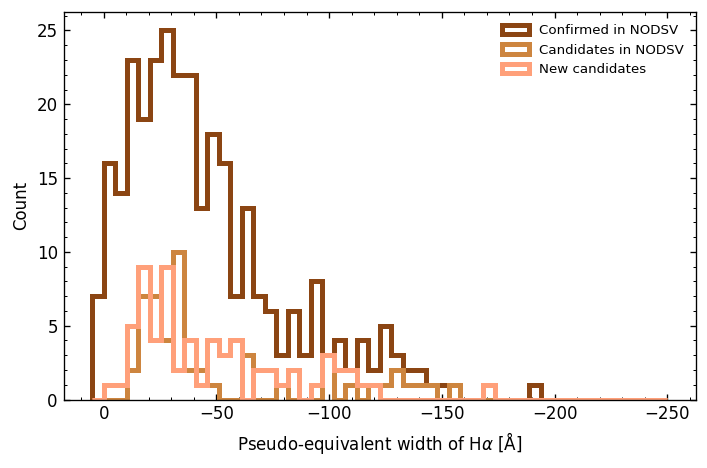}
\caption{Distribution of the pseudo-equivalent width of the H$\alpha$ emission line for the DR4 \texttt{SYST} sample. The sample comprises confirmed symbiotic stars listed in NODSV, candidate symbiotic stars listed in NODSV, and newly identified candidates not previously included in the NODSV.}
\label{fig:ews}
\end{figure}

The confirmation or rejection of these candidates requires dedicated follow-up observations, most importantly optical spectroscopy, and is therefore beyond the scope of this paper, which focuses exclusively on the processing and validation of the \textit{Gaia} DR4 variability classification at the data release. The scientific exploitation of the published candidate sample, including spectroscopic follow-up and the establishment of their true nature, is left to the community. Nevertheless, the high fraction of candidates associated with evolved stars or emission-line objects suggests that the published \texttt{SYST} sample provides a promising starting point for future searches. This is further supported by the distribution of the H$\alpha$ pseudo-equivalent widths\footnote{The supervised variability classification pipeline used the synthetic IPHAS H$\alpha$ colour as an input feature rather than the H$\alpha$ equivalent width.} (Fig.~\ref{fig:ews}; see \citealt{DR4-DPACP-239}), which shows that virtually all of the newly identified candidates exhibit strong H$\alpha$ emission, consistent with the properties of genuine symbiotic stars. This represents a marked improvement over the candidate sample obtained from \textit{Gaia} DR3 (\citealt{2026MNRAS.551g1344M}), where the absence of H$\alpha$ information among the classifier features resulted in a much larger contamination by LPVs and Mira variables, most of which do not exhibit strong H$\alpha$ emission. Spectroscopic confirmation of even a modest fraction of these candidates would lead to a significant increase in the currently known population of symbiotic stars in the Milky Way and, potentially, in the Magellanic Clouds. 

\begin{figure*}
\centering
\includegraphics[width=\linewidth]{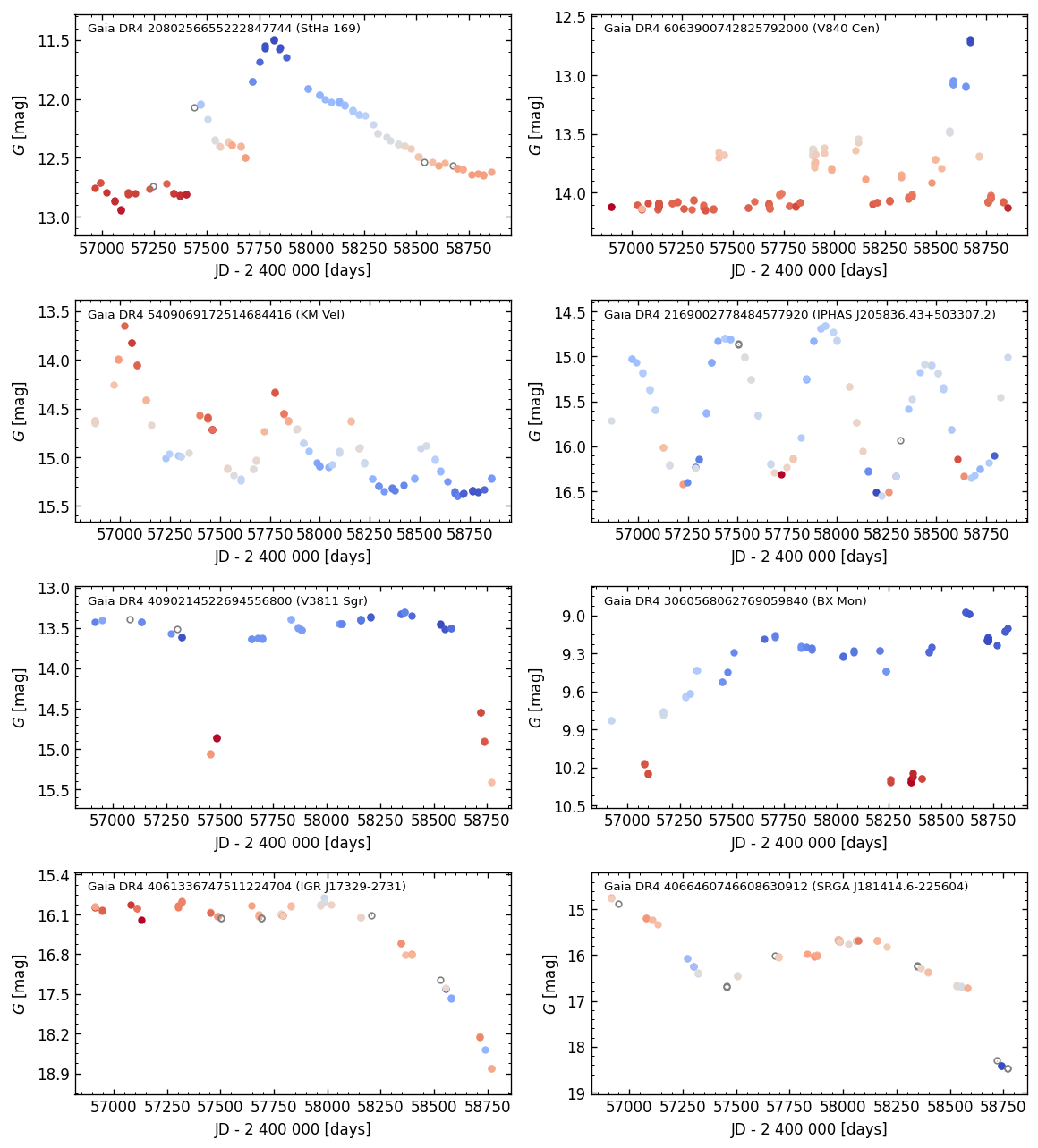}
\caption{\textit{Gaia} DR4 light curves of previously known symbiotic stars. The filled circles are colour-coded according to the contemporaneous $BP-RP$ colour, with the colour scale normalised independently for each object to emphasise relative colour variations. Empty grey circles indicate measurements for which no corresponding $BP-RP$ colour could be obtained. Uncertainties are generally smaller than the plotted symbols. The \textit{Gaia} DR4 source identifier is given in each panel together with the common object name mentioned in the text.}
\label{fig:light_curves}
\end{figure*}

\section{Completeness and contamination}\label{sec:completeness}

The \texttt{OvrCv} classifier output, together with the NODSV classifications discussed in the previous section and the validation described in Sect.~\ref{sec:classification}, allowed us to assess the completeness and contamination of the \texttt{SYST} class. We note that the cross-validated \texttt{OvrCv} output provides an unbiased estimate of the classifier performance for the objects included in the training sample, since the classification of each source is obtained without using that source for training.

Of the 595 sources initially assigned to the \texttt{SYST} class, we identified 127 as contaminants during validation. This corresponds to a contamination fraction of $127/595 = 21.3\%$. This value should be regarded as a lower limit, since the nature of some of the remaining sources is not yet firmly established. In particular, both newly identified \textit{Gaia} DR4 candidates and objects previously reported as symbiotic-star candidates may still not turn out to be genuine symbiotic systems. Further investigation of these sources may therefore reveal a higher level of contamination in the \texttt{SYST} class.

The completeness can be estimated from the confirmed symbiotic stars in the reference sample. Of the 340 confirmed symbiotics, 238 are recovered as \texttt{SYST} by the cross-validated \texttt{OvrCv} classifier. The corresponding recovery rate is therefore $238/340 = 70.0\%$. This value represents the recovery of confirmed \texttt{SYST} in the present reference sample and should not be interpreted as the completeness of the classifier with respect to the entire underlying population of Galactic symbiotic stars, for which the true population size and selection effects are not known.

It is worth noting that the fraction of the total Galactic stellar population accessible to \textit{Gaia} cannot be directly translated into the completeness expected for symbiotic stars. Since all symbiotic systems contain a red-giant donor, they are intrinsically much more luminous than the low-mass stars that dominate the Galactic population and should therefore be detectable by \textit{Gaia} over a substantial fraction of the Galaxy. The main limitations are instead expected from extinction and crowding, particularly towards the Galactic plane and bulge. 

The \textit{Gaia} DR4 search nevertheless provides an interesting perspective on the long-standing discrepancy between the observed and theoretically predicted Galactic population of symbiotic stars. Despite an all-sky search among nearly $2.8\times10^8$ variable sources, only 75 previously unreported symbiotic-star candidates survived our validation (some likely extragalactic). This number is comparable to the yield of recent spectroscopic searches. For example, \citet{2025ApJ...987..147C} analysed nearly 12 million low-resolution Large Sky Area Multi-Object Fiber Spectroscopic Telescope (LAMOST) spectra, selected approximately 58 thousand emission-line sources, and identified only two new symbiotic candidates, while \citet{2025ApJ...995...14Z} began with 13.3 million LAMOST spectra, reduced the sample to $\sim$400 thousand giant candidates, and ultimately reported fewer than 30 new symbiotic candidates. Although these surveys have different selection effects and remain incomplete, their broadly consistent yields provide no observational indication of a Galactic symbiotic population approaching the highest theoretical estimates of several hundred thousand systems. A substantially larger population than currently known remains possible, particularly in highly extincted regions, but the available observational evidence increasingly disfavours the largest population predictions (several orders of magnitude larger than currently known) and may indicate that the corresponding binary population synthesis models require revision.

\section{\textit{Gaia} DR4 light curves of symbiotic stars}\label{sec:light_curves}

\begin{figure}
\centering
\includegraphics[width=\linewidth]{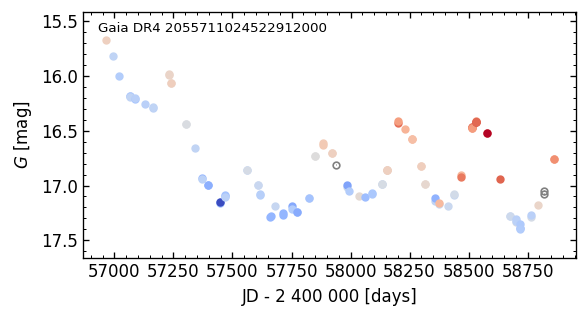}
\includegraphics[width=\linewidth]{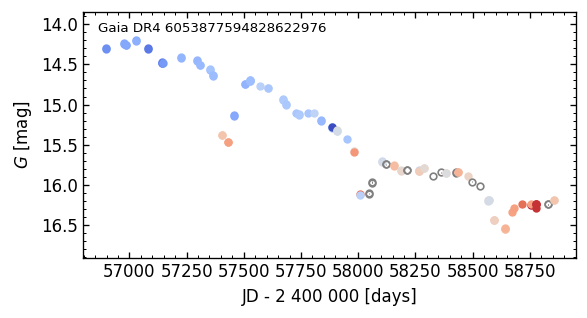}
\includegraphics[width=\linewidth]{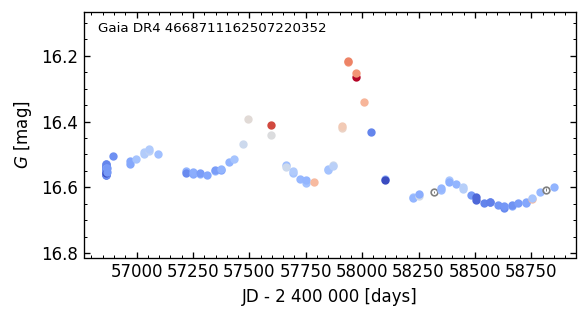}
\caption{\textit{Gaia} DR4 light curves of selected objects not previously identified as symbiotic candidates, plotted as in Fig. \ref{fig:light_curves}. The \textit{Gaia} DR4 source identifier is given in each panel.}
\label{fig:light_curves_new}
\end{figure}

To demonstrate the scientific potential of the \textit{Gaia} DR4 epoch photometry, we present several representative light curves of known symbiotic stars and newly identified candidates in Figs.~\ref{fig:light_curves} and \ref{fig:light_curves_new}. One of the key strengths of the \textit{Gaia} epoch photometry is its reliable coverage over a broad range of magnitudes, which is difficult to achieve with many other all-sky surveys, while the simultaneous availability of $BP-RP$ colour information provides an additional diagnostic of the colour evolution of the sources. The light curve of StHA~169 clearly shows its prominent 2016 outburst, originally detected by \citet{2016ATel.9036....1M} and subsequently studied by \citet{2016IBVS.6176....1M}. However, the published light curve contains only a handful of measurements, and the system has not been revisited since. Another example is V840~Cen, a symbiotic star known to undergo outbursts \citep{1986IAUC.4180....1L}, whose recent photometric behaviour has not yet been investigated in detail. 

The light curves of KM~Vel and IPHAS~J205836.43+503307.2 exhibit pronounced Mira-like pulsations. The former shows some additional long-term trends. The latter has been proposed to host a rare carbon Mira \citep{2011A&A...529A..56C}; only five other Galactic symbiotic systems of this type are currently known \citep{2025A&A...699A.117M}. Nevertheless, the Mira pulsations themselves had not previously been confirmed. The light curve of V3811~Sgr provides strong evidence for eclipses, the presence of which was suggested by \citet{2013AcA....63..405G} but remained unconfirmed. The long-term variability of BX~Mon displays an unusually complex evolution, including the eclipses reported by, e.g. \citet{1998A&A...336..637D}. 

IGR~J17329$-$2731 and SRGA~J181414.6$-$225604, both members of the rare class of symbiotic X-ray binaries that host a neutron-star accretor \citep{2018A&A...613A..22B,2022ApJ...935...36D}, exhibit remarkable deep fading episodes. The latter is known to host a dust-producing Mira variable, and these fadings were interpreted by \citet{2022ApJ...935...36D} as episodes of dust obscuration. Although the donor in IGR~J17329$-$2731 has not been confirmed as a Mira variable, its late spectral type (M6; \citep{2017ATel10682....1R}) suggests that the same mechanism may be responsible for its deep fading. Interestingly, \citet{2022MNRAS.513...42B} report short-lived X-ray obscuration events in this system, lasting only a few days, and suggest that they are caused by substructures in the clumpy wind of the giant. Whether the optical fadings and the X-ray obscuration events are related remains an open question.

Figure~\ref{fig:light_curves_new} presents three illustrative examples of light curves of newly identified symbiotic candidates. Gaia DR4 2055711024522912000 has previously been classified as an LPV. While its variability is broadly consistent with this classification (not unexpected for symbiotic stars), the first part of the \textit{Gaia} light curve exhibits a gradual decline that could represent the fading phase of a symbiotic outburst, should its symbiotic nature be confirmed. Gaia DR4 6053877594828622976, also previously classified as an LPV, shows a pronounced long-term decline in brightness reminiscent of the evolution observed in slow symbiotic novae. In addition, the light curve displays three well-defined brightness dips that may correspond to eclipses. After removing the long-term trend with a linear fit, we performed a string-length analysis of the residual light curve, based on the coherence of the phase-folded data for trial periods, and obtained a period of $\sim$602 days. This period is consistent with the spacing of the observed dips and lies within the typical orbital-period range of S-type symbiotic stars, whose period distribution peaks around 500--600 days \citep[see e.g.][and references therein]{2025Galax..13...49M}.

The final example is Gaia DR4 4668711162507220352, coincident with SMP LMC 104A. Although it is currently classified as a planetary nebula, its photometric behaviour appears inconsistent with that of a typical planetary nebula (PN). The \textit{Gaia} DR4 light curve shows two prominent brightening events (likely due to pulsations) superimposed on lower-amplitude periodic variability, a combination that is more suggestive of a D-type symbiotic star. \citet{2020A&A...642A..71H} argue against a symbiotic interpretation of the object, preferring a PN classification because their optical spectrum did not reveal evidence for a red giant. However, this does not exclude a D-type symbiotic star, as the Mira donor in these systems is often heavily obscured by circumstellar dust and may not contribute significantly to the optical continuum. In such cases, the symbiotic nature is frequently established through infrared spectroscopy and/or long-term photometric variability \citep[see e.g.][and references therein]{2026A&A...710A.298M}.

We note, however, that there appears to be some confusion regarding the identification of the above-mentioned object in the literature. In discussing SMP LMC 104A (RA = 04:25:32.19, Dec = -66:47:16.3), \citet{2020A&A...642A..71H} states that its possible symbiotic nature had already been suggested by \citet{2017A&A...606A.110I}. However, the latter work refers to SMP LMC 104 (RA = 04:24:37.49, Dec = -69:42:21.7) rather than SMP LMC 104A. Although \citet{2017A&A...606A.110I} do not provide coordinates explicitly, they based their analysis on the catalogue of \citet{2006A&A...456..451L}, which lists both objects separately. Therefore, it seems probable that \citet{2017A&A...606A.110I} analysed SMP LMC 104, while \citet{2020A&A...642A..71H} studied SMP LMC 104A. Consequently, SMP LMC 104A has not previously been proposed as a symbiotic star and is therefore a new candidate identified through the \textit{Gaia} DR4 variability classification.


\section{Conclusions}

We have presented the construction of the symbiotic-star training sample and the validation of the supervised variability classification adopted for the \textit{Gaia} DR4 release. In contrast to the \textit{Gaia} DR3 classifier, we manually curated the training sample using only confirmed symbiotic stars, individually verified all source identifications, and performed dedicated validation before assigning the published \texttt{SYST} best class. The validation procedure reduced the initial classifier output of 595 objects to a final catalogue of 468 sources assigned the \texttt{SYST} best class. This total includes 336 objects from the training set of symbiotic stars.

The validation strategy combined simple infrared criteria with an individual inspection of all candidates using their \textit{Gaia} DR4 light curves and available literature information. We adopted this approach to maximise the completeness of this intrinsically rare class while maintaining a high-purity published sample. At the same time, the complete classifier output remains available in the \textit{Gaia} archive, allowing users to construct alternative samples optimised for specific scientific applications.

The introduction of synthetic H$\alpha$ photometry fundamentally changed the failure mode of the classifier. In DR3, symbiotic stars were primarily confused with pulsating red giants. These contaminants are largely eliminated in DR4, and the remaining confusion is almost exclusively with other emission-line objects, most notably Be stars, planetary nebulae, and post-AGB stars. The validation presented here demonstrates that many of these contaminants are intrinsically hot emission-line objects whose strong interstellar reddening shifts them into the photometric parameter space occupied by symbiotic stars.

A comparison with the New Online Database of Symbiotic Variables confirms that a large fraction of previously known Galactic symbiotic stars is successfully recovered. In addition, the published catalogue contains 75 objects that have not previously been proposed as symbiotic stars, representing a valuable sample of new candidates for spectroscopic follow-up. Even if only a fraction of these candidates is ultimately confirmed by the community, they will substantially increase the currently known population of symbiotic stars.

The results also provide a new perspective on the long-standing discrepancy between the observed and theoretically predicted Galactic population of symbiotic stars. The 75 new candidates identified here are comparable in number to the yields of recent spectroscopic searches, despite the very different selection methods, and suggest that the currently known population is unlikely to be underestimated by several orders of magnitude. 

The \textit{Gaia} DR4 epoch photometry itself represents an important scientific resource. The examples presented in this paper demonstrate that the DR4 light curves reveal previously unexplored long-term variability, outbursts, eclipses, and Mira pulsations in both known symbiotic stars and newly identified candidates. The combination of homogeneous all-sky variability information with the published classifier probabilities therefore provides an excellent starting point for future studies of these binaries and for expanding the census of symbiotic stars in the Milky Way and nearby galaxies.

Finally, although this work focuses on supervised variability classification, \textit{Gaia} DR4 also provides the first unsupervised representation of more than $10^8$ variable sources in a neural-network latent space \citep{DR4-DPACP-298}. This astrophysically motivated representation is independent of any predefined taxonomy and complements the supervised classifications by enabling data-driven exploration of the variable-star population. While symbiotic stars are not completely separated from neighbouring classes such as LPVs and YSOs, they occupy characteristic regions of the latent space, making this new product a promising complementary tool for future searches for symbiotic stars and for investigating their relationships with other classes of variable objects.
\section*{Data availability}
Table \ref{tab:coordinates} is available in electronic form at the CDS via anonymous ftp to cdsarc.u-strasbg.fr (130.79.128.5) or via http://cdsweb.u-strasbg.fr/cgi-bin/qcat?J/A+A/.
\begin{acknowledgements}
The research of J.M. was supported by the Czech Science Foundation (GACR) project no. 24-10608O. This work presents results from the European Space Agency (ESA) space mission {\it Gaia}. {\it Gaia} data are being processed by the {\it Gaia} Data Processing and Analysis Consortium (DPAC). Funding for the DPAC is provided by national institutions, in particular the institutions participating in the {\it Gaia} Multilateral Agreement (MLA). The {\it Gaia} mission website is \url{https://www.cosmos.esa.int/gaia}. The {\it Gaia} archive website is \url{https://archives.esac.esa.int/gaia}. The detailed list of acknowledgements for the {\it Gaia} mission and data processing can be found in \citet{DR4-DPACP-297} and at \url{https://gea.esac.esa.int/archive/documentation/GDR4/Miscellaneous/sec_acknowl}. Instructions for how to acknowledge the use of {\it Gaia} data are given at \url{https://www.cosmos.esa.int/web/gaia-users/credits}.
\end{acknowledgements}

%
\bibliographystyle{aa} 
\bibliography{bibliography} 

\begin{appendix}
    
    \begin{table*}
    \section{List of \textit{Gaia} DR4 IDs of new symbiotic candidates}
    \renewcommand{\arraystretch}{1.2}
\caption{\textit{Gaia} DR4 \texttt{sourceid} and coordinates of 75 newly identified symbiotic candidates.}
\label{tab:coordinates}
\centering
\begin{tabular}{lcc}
\hline\hline
\textit{Gaia} DR4 .. & RA [deg] & DEC [deg] \\
\hline
4668711162507220352 & 66.3841 & $-66.7879$ \\
4654068416406146048 & 67.8162 & $-71.2911$ \\
4658237970749106432 & 78.6965 & $-69.2450$ \\
4658138842813553024 & 80.0396 & $-69.8942$ \\
4657648529385164928 & 85.1416 & $-69.4194$ \\
4657598054926285440 & 85.4323 & $-69.6273$ \\
4657581867162059904 & 86.3159 & $-69.7800$ \\
\ldots & \ldots & \ldots \\
\hline
\end{tabular}
\tablefoot{
The full table is available in electronic form.}
\end{table*}
\end{appendix}
\end{document}